\documentclass[letterpaper, 10 pt, conference]{ieeeconf}
\usepackage{amsmath,amssymb,amsfonts}
\allowdisplaybreaks
\usepackage{cite}
\usepackage{xcolor}

\newcommand{\rev}[1]{{\color{black}#1}}

\newcommand{\revb}[1]{\leavevmode{\color{black}#1}}

\newcommand{\revg}[1]{\leavevmode{\color{black}#1}}

\newcommand{\CDC}[1]{\textcolor{red}}
\newcommand{\sr}{\stackrel}
\newcommand{\tri}{\sr{\triangle}{=}}
\newcommand{\rar}{\rightarrow}
\newcommand{\hso}{\hspace{.1in}}
\newcommand{\hst}{\hspace{.2in}}
\newcommand{\bea}{\begin{eqnarray}}
\newcommand{\eea}{\end{eqnarray}}
\providecommand{\Xset}{{\mathbb X}}
\providecommand{\Yset}{{\mathbb Y}}
\providecommand{\Uset}{{\mathbb U}}

\newtheorem{theorem}{Theorem}
\newtheorem{lemma}{Lemma}
\newtheorem{proposition}{Proposition}
\newtheorem{corollary}{Corollary}
\newtheorem{definition}{Definition}
\newtheorem{assumption}{Assumption}
\newtheorem{remark}{Remark}
\newtheorem{example}{Example}

\renewenvironment{proof}[1][Proof]{\par\noindent\hspace{2em}{\itshape #1: }}{\hspace*{\fill}~\QED\par}

\title{\LARGE \bf Existence of Nash Equilibria in Decentralized POMDPs with Delayed Sharing Patterns: A Dynamic Programming Approach}

\author{Umarbek Guvercin$^{1}$, Seddik Djouadi$^{1}$, Charalambos D. Charalambous$^{2}$
\thanks{$^{1}$U.~Guvercin and S.~Djouadi are with the Department of Electrical Engineering and Computer Science, University of Tennessee, Knoxville, TN 37996, USA
{\tt\small \{mdjouadi,ugvercin\}@utk.edu}}%
\thanks{$^{2}$C.~D.~Charalambous is with the Department of Electrical and Computer Engineering, University of Cyprus, Nicosia 1678, Cyprus
{\tt\small chadcha@ucy.ac.cy}}%
}

\begin{document}

\maketitle
\thispagestyle{empty}
\pagestyle{empty}

\begin{abstract}
We consider finite-horizon partially observable Markov decision problems (POMDPs) with multiple agents under $T-$step delayed-sharing information patterns, in which each agent is assigned  an  individual  payoff. We formulate such decentralized  non-cooperative games  using the notion of  decentralized Nash \rev{equilibrium}-simultaneous best-response randomized (or behavior) policies of all agents. We derive dynamic programming (DP) equations  for the  agent's best-response policies  when all other agents' policies are fixed,  and we  show a verification theorem (solutions to the equations produce best response policies). Subsequently, we establish existence of randomized policies which constitute a  decentralized \rev{Nash equilibrium.} 
 For non-cooperative games that admit an exact potential, e.g., identical interest games,   we show existence  of deterministic simultaneous best-response policies. 

The approach is based on compressing each  agent's information pattern  into  a private belief,  a private information component,   and a common information component shared by all agents, called {\it semi-separated sufficient statistic} for the agent's policies.  \rev{We} establish that each best-response   is a DP equation that depends on the agent's actions and not the policies. We show that each DP  equation has a unique solution  and the value function is concave and piecewise linear in the private belief. Then we prove existence of a Nash equilibrium in {\it randomized (behavior) policies},  by invoking  the structural properties of semi-separated policies, the  perfect recall of the delayed-sharing patterns and Kuhn's theorem.  The paper includes an example to illustrate the application of the coupled DP equations. 

\end{abstract}

\section{Introduction}
\label{sec:int}
Witsenhausen's  \cite{witsenhausen1971}  decentralized  partially observable Markov decision problem (POMDP) with {\it delayed sharing information patterns} \rev{
is extensively analyzed in the  literature,\revg{ \cite{kurtaran-sivan1973,sandell-athans1974,kurtaran1975,yoshikawa1975,varaiya-walrand1978,kurtaran1979,hsu-marcus:1982,nayyar-mahajan-teneketzis2011,nayyar-mahajan-teneketzis2013,nayyar-teneketzis2019,OoiVerboutLudwigWornell1997}}, from the point of view of optimizing a single payoff common to all policies applied by the multiple controls}. This gave rise to the {\it common  DP approach} that characterizes the team or global optimality of all policies, \rev{based on}   a single value function  conditional on the shared or common information to all policies. \revg{Related recent work on information sharing and common-information representations in multi-agent reinforcement learning includes \cite{LiuZhang2023,KaoSubramanian2022}.}


Recently, Witsenhausen's  \cite{witsenhausen1971}  decentralized  POMDP with delayed sharing patterns is analyzed using a decentralized \rev{ {\it best-response DP approach}}  \cite{charalambous-guvercin-djouadi:arxiv2026-04-26}, which is reminiscent \revg{of}  the notion of person-by-person (PbP) optimality of static team theory \cite{marschak1955,radner1962,marschak-radner1972}. Each control station's policy  is assigned an individual cost-to-go  conditioned on the station's  own information pattern, while the policies of all other  control stations  are held fixed. This gives rise to multiple coupled DP equations that characterize the best-response policies of the control stations. The main motivation for the  best-response DP equation approach is the following \cite{charalambous-guvercin-djouadi:arxiv2026-04-26}.  (1)  It  retains the two fundamental properties of classical centralized POMDPs \cite{bertsekas-shreve1978,kumar-varayia:B1986,hernandezlerma-lasserre1996}: each best-response DP equation is optimized over the action spaces  of the policies and not their   strategy spaces;  the sufficient statistic of each \rev{best-response policy is expressed  in terms of  private information state or  belief and a common information component  or information state   shared by all policies, that  depend on actions and not policies. 
(2) It handles information patterns when  the  delayed sharing  or common information  component is absent. (3) } It fully characterizes simultaneous best-response policies by solutions of  coupled DP equations. 

In this paper, we generalize  the decentralized  {\it best-response DP approach} of POMDPs under  delayed-sharing information patterns  \cite{charalambous-guvercin-djouadi:arxiv2026-04-26}   to  decentralized non-cooperative games,  in which each control policy is assigned its individual payoff.  We prove that decentralized Nash-equilibrium policies exist in the  class of randomized (or behavior)  policies, while for the special case of team problems i.e., when all payoffs are identical, we show  it is sufficient to consider deterministic policies.

\subsection{The Decentralized Non-Cooperative Game of this Paper}
We consider POMDPs  (see Section~\ref{sect:model} for full description) with multiple observation posts collecting data $Y_t^k : \Omega \rar {\mathbb Y}_t^k$ and  multiple  control stations  applying actions  $U_t^k : \Omega \rar {\mathbb U}_t^k$,    $\forall k\in{\mathbb Z}_+^K \tri \{1,\ldots, K\}$, operating  over a time  horizon $t \in T_+^n\tri \{1, \ldots, n\}$.   Each control station $k \in {\mathbb Z}_+^K$ is    assigned an individual payoff $J_n^k(U^{(K)})={\mathbb E}\big\{\sum_{t=1}^n \ell^k(t,X_t,U_t^{(K)})\big\}$,  where   {$X_t: \Omega \rar {\mathbb X}_t$} is an  unobservable state process,   $U_t^{(K)}=(U_t^1,\ldots,U_t^K)\in {\mathbb U}_t^{(K)}$ are the control processes  of  all the  control stations. Each station $k \in {\mathbb Z}_+^K$ is assigned a delayed sharing information pattern $I_t^k \tri \big\{\Delta_t^{(K)}, \Lambda_t^k\big\}$, where $\Delta_t^{(K)}: \Omega\rar {\mathbb D}_t^{(K)}$ is the common or shared delayed sharing component of all stations  and {$\Lambda_t^k : \Omega \rar {\mathbb L}_t^k$} is the private component only available to the $k$ control station, for all $t \in T_+^n$. For each station $k \in {\mathbb Z}_+^K$, the policy applied by the $k$ control station is randomized, i.e., a conditional probability measure $\pi_t^k(du_t^k\big|I_t^k), t=1, \ldots, n$.  \\
We are interested in the notion of a {\it decentralized  Nash equilibrium} \cite{nash1951}, in the following sense:  
a $K-$tuple $\pi^{(K),o}\tri\{\pi^{1,o},  \ldots, \pi^{K,o}\}$ is called a {\it decentralized Nash equilibrium under delayed sharing} if,
\begin{align}
& {J}_{n}^k(\pi^{k,o}, \pi^{-k,o}) \leq  {J}_{n}^k(\pi^{k}, \pi^{-k,o}), \hso
 \forall \pi^k, \;  \forall k \in {\mathbb Z}_+^K. \label{pbp-int}
\end{align}
This   {\it non-cooperative game} is   distinct from the classical   Nash equilibrium \cite{nash1951} {in} that the information patterns assigned to the policies are different.
It is also distinct from the cooperative or team formulation in \cite{charalambous-guvercin-djouadi:arxiv2026-04-26}, which considered identical payoffs  ${J}_{n}^k(\pi^{k}, \pi^{-k})= {J}_{n}(\pi^{k}, \pi^{-k}), \forall k$ such that (\ref{pbp-int}) holds. Static {\it decentralized non-cooperative games} are degenerate cases corresponding to a single stage, i.e., $n=1$. 

%

\subsection{Main Contributions of the Paper}
In this paper we develop a DP  approach for the  non-cooperative decentralized POMDPs with delayed sharing patterns described above. We show that a sufficient statistic for the best-response of the $k$ policy, $\pi_t^k$ is   $(\Xi_t^k,\Delta_t^{(K)},\Lambda_t^k)$, where $\Xi_t^k$ is its {\it private belief}-the joint {probability} measure (PM)  that satisfies a recursion,
\bea
\Xi_t^k[\Delta_t^{(K)},\Lambda_t^k]\tri  {\mathbb   P}_t(X_t\in dx_t, \Lambda_t^{-k}\in {d\lambda_t^{-k}}\big|\Delta_t^{(K)}, \Lambda_t^k)
\eea
where $\Lambda_t^{-k} \tri \{\Lambda_t^1, \ldots, \Lambda_t^{k-1}, \Lambda_t^{k+1}, \ldots, \Lambda_t^K\}$  are the private information components of all other policies except $\pi^k$.  By denoting realizations by lower case letters,  $(\Xi_t^k,\Delta_t^{(K)},\Lambda_t^k)=(\xi_t^k,\delta_t^{(K)},\lambda_t^k)$,  the 
policies are  $\pi_t^k= \pi_t^k(du_t^k\big|\xi_t^k, \delta_t^{(K)}, \lambda_t^k), \forall (t,k)$, called {semi-separated.} \\
For finite spaces we derive the following main results.

1) For each $k \in {\mathbb Z}_+^K$,  the best-response policy  $\pi_t^{k,o}(du_t^k\big|\xi_t^k, \delta_t^{(K)}, \lambda_t^k), \forall t$ is  characterized by a corresponding DP equation of the value function ${ V}_t^{\pi^{-k,o}}(\xi_t^k,\delta_t^{(K)}, \lambda_t^k  )$ of the $k$ policy,     and a verification theorem (Theorem~\ref{thm:dp}) holds.  Each  DP equation has  a unique solution and the value function \revg{is} concave and piecewise linear in the private belief $\xi_t^k$ (Theorem~\ref{thm:exist-vp-mn}), generalizing classical results of centralized POMDPs \cite{smallwood-sondik1973,sondik1978} to the decentralized setting.

2)  Existence of Nash equilibrium in randomized (behavior) policies, which coincides with the semi-separated policies  (Theorem~\ref{thm:exist-equilibrium}). The existence is established by first  restricting randomized policies to  finitely many deterministic policies, which yields a finite \revg{game. Then} we apply  Nash's theorem \cite{nash1951} to show existence of \revg{an} equilibrium in which policy  randomizes its deterministic policies; since the delayed-sharing patterns have perfect recall (Lemma~\ref{lem:precall}), Kuhn's theorem \cite{kuhn1953} converts this equilibrium into an equilibrium in behavior policies.

3)  Under the condition that the game admits an exact potential,  we show that Nash-equilibrium policies  {exist} in the class of deterministic policies; decentralized identical-interest games {are a special case} \cite{monderer-shapley1996} (Corollary~\ref{cor:pot}).  From these \revg{follows} the existence of simultaneous person-by-person optimal policies as a special case, corresponding to  identical payoffs. 

 4)  Analogous results to 1)-3)  for policies that compress the common data $\{\Delta_t^{(K)}| t=1, \ldots, n\}$ by a centralized information state that satisfies a Markov recursion.

{\it Organization.} Section~\ref{sect:model} introduces the decentralized {non-cooperative} game of POMDPs with delayed sharing and   the Nash-equilibrium  definition.  Section~\ref{discrete} gives the best-response DP equations. Section~\ref{sec:pot} derives  the existence of a {Nash equilibrium, with an application example (Example~\ref{prop:no-pure}). Section~\ref{sec:sep-is} discusses separated and information-state policies,} and Section~\ref{sec:concl} concludes.

{\it Notation.} ${\cal M}_1({\mathbb X})$ denotes  the set of probability measures (PMs) on a Borel space  $({\mathbb X}, {\cal B}({\mathbb X}))$, i.e., complete separable metric  spaces.   $ {\cal  K}({\mathbb X}\big| {\mathbb Y})$ denotes the set of stochastic kernels on ${\mathbb X}$ given another Borel space ${\mathbb Y}$, i.e., $K(\cdot|\cdot)\in {\cal  K}({\mathbb X}\big| {\mathbb Y})$ satisfies,    1) $\forall y \in {\mathbb Y}$, the set function $K(\cdot|y)$ is a probability measure
 $K(\cdot|y)\in {\cal M}_1({\mathbb X})$, 
2) $\forall A \in {\cal B}({\mathbb X})$, the function $K(A|\cdot)$ is
${\cal B}({\mathbb Y})$-measurable.
$Z_{j,m}\tri\{Z_j,\ldots,Z_m\}$, with the convention that $Z_{j,m}=\{\emptyset\}$ for $j>m$.

\section{Decentralized POMDPs with Delayed Sharing}
\label{sect:model}

\subsection{The POMDP}
We consider a POMDP with $K$ observation posts and control stations (agents), indexed by ${\mathbb Z}_+^K\tri \{1, 2, \ldots, K\}$, on the horizon $T_+^n\tri \{1,2, \ldots, n\}$, as follows.

\noindent (a) ${\mathbb X}_{1,n}\tri \prod_{t=1}^n {\mathbb X}_t$ is the Borel space of the unobservable state process $X_{1,n}\tri \{X_t\big|t \in T_+^n\}, X_t =x_t\in {\mathbb X}_t$;

\noindent (b)  {${\mathbb U}_{1,n}^{k}\tri \prod_{t=1}^n {\mathbb U}_t^k$} is a Borel  action space of the $k$ control process $U_{1,n}^k\tri \big\{U_t^k\big| t \in T_+^n\big\}, U_t^k=u_t^k \in {\mathbb U}_t^k$, and ${\mathbb U}_{1,n}^{(K)}\tri \prod_{k=1}^K{\mathbb U}_{1,n}^{k}$  is the joint action space of  {$U_{1,n}^{(K)}\tri \{U_{1,n}^k\big|k \in {\mathbb Z}_+^K\}$};

\noindent (c)  ${\mathbb Y}_{1,n}^{k}\tri \prod_{t=1}^n {\mathbb Y}_t^k$  is a Borel  space of  the $k$  observation process  $Y_{1,n}^k\tri \big\{Y_t^k\big| t \in T_+^n\big\}, Y_t^k=y_t^k\in {\mathbb Y}_t^k$, and 
${\mathbb Y}_{1,n}^{(K)}\tri \prod_{k=1}^K{\mathbb Y}_{1,n}^{k}$ is the joint  space  of  $Y_{1,n}^{(K)}\tri \{Y_{1,n}^k\big|k \in {\mathbb Z}_+^K\}$;

\noindent (d) For each $t\in T_+^{n-1} $,  $S_{t+1}(\cdot\big|\cdot) \in {\cal  K}({\mathbb X}_{t+1}\big| {\mathbb X}_{t}\times {\mathbb U}_{t}^{(K)})$  specifies the     conditional PM  of $X_{t+1}$  conditioned on   
$(X_{1, t},  Y_{1,t}, U_{1, t}^{(K)})=(x_{1, t},  y_{1,t}, u_{1, t}^{(K)}),  \forall t \in T_+^{n-1} $,
\bea
 {\bf P}_{t+1}(dx_{t+1}\big|x_{1, t},  y_{1,t}, u_{1, t}^{(K)})=S_{t+1}({dx_{t+1}}|x_t, u_t^{(K)}) . \label{i-d1}
 \eea
That is,    $(x_t, u_{t}^{(K)}) \in  {\mathbb X}_t \times {\mathbb U}_{t}^{(K)}  \longmapsto S_{t+1}(\cdot|x_t, u_{t}^{(K)}) \in {\cal M}_1({\mathbb X}_{t+1})$ is a PM  on ${\mathbb X}_{t+1}$ with  initial PM   {$S_{1}(dx_{1})$}.


 \noindent (e) For each $(t, k)\in T_+^{n} \times {\mathbb Z}_+^K$,  $Q_t^{k}(\cdot\big|\cdot)\in {\cal  K}({\mathbb Y}_{t}^k\big| {\mathbb X}_{t}\times {\mathbb U}_{t-1}^{(K)})$ specifies  the    conditional  PM of    $Y_{t}^{k}$,
    conditioned on $(X_{1,t}, Y_{1,t-1}^{(K)}, Y_t^{-k}, U_{1,t-1}^{(K)})=(x_{1,t}, y_{1,t-1}^{(K)}, y_t^{-k}, u_{1,t-1}^{(K)})$, 
\bea
 {\bf P}_t(dy_{t}^k| x_{1,t}, y_{1,t-1}^{(K)},y_t^{-k},  u_{1,t-1}^{(K)}) 
 =Q_{t}^k( dy_t^k|x_t,  u_{t-1}^{(K)}) \label{i-d2}
 \eea
 with initial PM {$Q_{1}^k( dy_1^k|x_1)$}. 
By Bayes' rule and   (\ref{i-d2}) we define,
\begin{align}
Q_{t}^{(K)}(dy_t^{(K)} |x_t,  u_{t-1}^{(K)}) 
\tri  \prod_{k=1}^K Q_{t}^k(dy_t^k |x_t,u_{t-1}^{(K)} ), \hso \forall t. \label{i-d2-j-2}  
 \end{align}
 (f) For each $k \in {\mathbb  Z}_+^K$, $\ell^k(\cdot): T_+^n\times {\mathbb X}_t \times {\mathbb U}_t^{(K)}\rar {\mathbb R}$, $(t,x_t,u_t^{(K)}) \longmapsto \ell^k(t,x_t,u_t^{(K)})$ is a bounded measurable  cost per stage.

%
%



\subsection{Delayed Sharing Information Patterns}
Following \cite{witsenhausen1971}, the data available to the  station $k\in {\mathbb Z}_+^K$ at time $t\in T_+^n$ is $\{Y_{1,t}^k, U_{1,t-1}^k\}=\Delta_t^k\cup\Lambda_t^k$, where, for an arbitrary but fixed delay $T\in \{0,1,\ldots, n\}$,
\begin{align}
 \Delta_t^k \tri    \Big\{Y_{1, t-T}^k, U_{1,t-T-1}^k \Big\},\hso   \Lambda_t^k \tri     \Big\{Y_{t-T+1, t}^k, U_{t-T, t-1}^k \Big\}\revb{.} \label{eq-DL}
\end{align}
Here, $\Delta_t^k$ is  the $T-$step delayed component shared with all other stations and {$\Lambda_t^k$ is}  the private component available only to station $k$; their  realizations  are denoted by lower case letters $\delta_t^k\in{\mathbb D}_t^k$, $\lambda_t^k\in{\mathbb L}_t^k$. The information pattern of station $k$ at time $t$ is denoted by $I_t^k$ and defined by
\begin{align}
I_t^k \tri \Lambda_t^k \cup \Delta_t^{(K)}, \hso \Delta_t^{(K)}\tri  \big\{ \Delta_t^1,\ldots, \Delta_t^{K}\big\}, \label{ISG-1}
\end{align}
with realization $i_t^k=\{\delta_t^{(K)},\lambda_t^k\}\in {\mathbb I}_t^k\tri{\mathbb D}_t^{(K)}\times{\mathbb L}_t^k$. We use the notation $\Delta_t^{(K)}=\Delta_t^k\cup\Delta_t^{-k}$, with $\Delta_t^{-k}\tri\{\Delta_t^j: j\neq k\}$, and similarly $\Lambda_t^{(K)}=\Lambda_t^k\cup\Lambda_t^{-k}$. 

\subsection{Randomized Policies and Nash Equilibrium}
\begin{definition}(Randomized delayed-sharing policies)
\label{def:rs}\\
(a) A randomized or behavior policy of station $k$ is a sequence of conditional PMs $\pi_{1,n}^k=\{\pi_t^{k}(\cdot|i_t^k)| t\in T_+^n\}$, $i_t^k \longmapsto \pi_{t}^{k}(\cdot|i_t^k)\in {\cal M}_1({\mathbb U}_t^k)$, such that
\begin{align}
& {\mathbb P} \Big\{U_{t}^k \in du_{t}^k \big| X_{1,t}=x_{1,t},Y_{1,t}^{(K)}=y_{1,t}^{(K)},  U_{1,t-1}^{(K)}=u_{1,t-1}^{(K)}, \nonumber \\
&U_t^{-k}=u_t^{-k}\Big\}=
 \pi_{t}^{k}(du_t^{k} |i_t^{k}), \hso  \forall (t,k). \label{r-s-1}
\end{align}
We denote  the set of such  policies $\pi_t^k(\cdot|i_t^k), t=1,\ldots, n$   by  ${\cal P}_{1,n}^{k}\tri \prod_{t=1}^n {\cal  P}_{t}^{k}$,  ${\cal  P}_{1,n}^{(K)}\tri \prod_{k=1}^K {\cal  P}_{1,n}^{k}$, i.e., $\pi_t^k(\cdot|i_t^k) \in {\cal P}_t^k$.\\
(b) A deterministic policy of station $k$ is a sequence of measurable maps $\gamma_t^k: {\mathbb I}_t^k  \rar {\mathbb U}_t^k$, identified with $\pi_t^k(\cdot|i_t^k)=\delta_{\gamma_t^k(i_t^k)}(\cdot)$, the Dirac measure at $\gamma_t^k(i_t^k)$. {We} denote the set of such policies {by} ${\Gamma}_{1,n}^{k}\tri \prod_{t=1}^n {\Gamma  }_{t}^{k}$, and ${\Gamma}_{1,n}^{(K)}\tri \prod_{k=1}^K {\Gamma}_{1,n}^{k}$.
\end{definition}

We write $\pi^{-k}\in{\cal P}_{1,n}^{-k}\tri\prod_{j\neq k}{\cal P}_{1,n}^j$ for the policies of all stations except the  $k$ policy, $\pi_t^{k}$ 
and similarly for $\gamma^{-k}\in\Gamma_{1,n}^{-k}$.

The  payoff {\it of the $k$ control station} for  $\pi^{(K)} \in {\cal  P}_{1,n}^{(K)}$,  is
\begin{align}
&J_{n}^k (\pi^{(K)}) \tri {\mathbb E}^{{\pi^{(K)}}} \Big\{ \sum_{t=1}^{n} \ell^k(t, X_t, U_t^{(K)}) \Big\}, \; \forall  k \in {\mathbb Z}_+^K   \label{i8-cost_a}
\end{align}
where ${\mathbb E}^{{\pi^{(K)}}}$ is the expectation w.r.t. the joint PM of $(X_{1,n}, Y_{1,n}^{(K)},  U_{1,n}^{(K)})$ induced by the given $\pi^{(K)}\in {\cal P}_{1,n}^{(K)}$.

\begin{definition}(Decentralized Nash equilibrium under delayed sharing)
\label{def-pbp}\\
A $K-$tuple $\pi^{(K),o}\tri\{\pi^{1,o},  \ldots, \pi^{K,o}\} \in {\cal  P}_{1,n}^{(K)}$ is called a  {\it decentralized Nash equilibrium under delayed sharing} if, {$\forall k \in {\mathbb Z}_+^K$,}
\bea 
 {J}_{n}^k(\pi^{k,o}, \pi^{-k,o}) \leq  {J}_{n}^k(\pi^{k}, \pi^{-k,o}), \;
 \forall \pi^k \in {\cal P}_{1,n}^{k}  \label{pbp}
\eea
i.e., $J_{n}^k(\pi^{k,o}, \pi^{-k,o}) =  \inf_{\pi^{k}\in {\cal P}_{1,n}^{k}} J_n^k(\pi^k,\pi^{-k,o})$.\\
 It is called  {\it deterministic (pure) decentralized Nash equilibrium} if $\pi^{k,o}\in \Gamma_{1,n}^k$, $\forall k$, and {\it randomized (behavior)} otherwise.
\end{definition}

{\it Terminology.} Inequalities  (\ref{pbp}) are  the ordinary Nash equilibrium inequalities; the clarification ``under delayed sharing'' specifies  that  policies are measurable w.r.t. the asymmetric information patterns (\ref{ISG-1}). We avoid the word {\it sequential} in the name of the equilibrium so as not to suggest the extensive-form refinement {\it sequential equilibrium}.
Unlike the identical-payoff case, the equilibrium $K-$tuple is in general non-unique and distinct equilibria may carry distinct payoff vectors $(J_n^1, \ldots, J_n^K)$; the uniqueness asserted in Theorem~\ref{thm:exist-vp-mn}.(1) is uniqueness of a {\it fixed-opponent} value function.

{\it Nash and potential games.} Definition~\ref{def-pbp} is a generalization of the classical Nash equilibrium \cite{nash1951};  the only difference is  that the information patterns assigned to the policies are \rev{different. }
Existence in behavior policies is shown in  Theorem~\ref{thm:exist-equilibrium}. Classical potential games \cite{monderer-shapley1996} arise as the special case in which the induced deterministic-policy game admits an exact potential, in which case a deterministic equilibrium exists; we show this in  Corollary~\ref{cor:pot}.  Identical interest, i.e.,  $\ell^1=\ldots=\ell^K$ is a degenerate case.

\begin{lemma}(Perfect recall of  information patterns)
\label{lem:precall}\\
Fix $k \in {\mathbb Z}_+^K$,  {$T\in \{0,1, \ldots, n\}$}. For every $t \in T_+^n$ it holds that, \\
(1) {\it (individual recall)} $I_t^k \supseteq \big\{Y_{1,t}^k, U_{1,t-1}^k\big\}$;\\
(2) {\it \rev{(nested)}} $I_t^k \subseteq I_{t+1}^k$, $\forall t \in T_+^{n-1}$;\\
(3) {\it (perfect recall)} \rev{ $I_t^k\subseteq I_{t+1}^k$.} 
\end{lemma}
\begin{proof}
\rev{\revg{Follows} from the definitions of $\Delta_t^k$, $\Lambda_t^k, I_t^k$.} 
\end{proof}

Part (3)  uses the monotonicity of the {\it common} component, since $I_s^k$ contains $\Delta_s^{(K)}$, which involves the other stations' data; it is the form required by Kuhn's theorem in Theorem~\ref{thm:exist-equilibrium}.

\section{Best-Response DP for Semi-Separated Policies}
\label{discrete}

\subsection{Value Processes and Private Beliefs}
For station $k$ and fixed $\pi^{-k,o}\in{\cal P}_{1,n}^{-k}$, the value process conditioned on  any $I_t^k=i_t^k$ is
\begin{align}
 & {\cal V}_{t}^{\pi^{k,o},\pi^{-k,o}}(i_t^k) \tri   \inf_{  \pi^{k}\in {\cal P}_{t,n}^k}  {J}_{t,n}^{\pi^{k},\pi^{-k,o}}(i_t^k), \label{opt-ctg-g}\\
&{J}_{t,n}^{\pi^{k},\pi^{-k,o}}(i_t^k)
 \tri   {\mathbb E}^{^{\pi^k, \pi^{-k,o}}} \Big\{  \sum_{j=t}^{n} \ell^{k}(j, X_j,U_j^k, U_j^{-k}) \Big|i_t^k \Big\}.    \label{opt-ctg-pbp-tc}
\end{align}
This  is naturally expressed in terms of  the {\it private} conditional PM  of the extended state $S_t^{-k}\tri(X_t,\Lambda_t^{-k})$ given $I_t^k$,
\begin{align}
& \Xi_t^k[i_t^k](dx_t, d\lambda_{t}^{-k})\tri {\bf P}_t^{{\pi^k, \pi^{-k}}} (dx_t, d\lambda_{t}^{-k}\big|I_t^k), \label{pPM}
\end{align}
where $I_t^k \longmapsto  \Xi_t^k[i_t^k](\cdot,\cdot) \in {\cal M}_1({\mathbb X}_t\times{\mathbb L}_t^{-k})$. We denote realizations by   $\Xi_t^k[I_t^k=i_t^k]=\xi_t^k[i_t^k]$,   a measurable function of the data  $I_t^k=i_t^k$ (these are stochastic kernels).
 We write $s_t^{-k}\tri (x_t,  \lambda_t^{-k})\in   {\mathbb S}_t^{-k} \tri  {\mathbb X}_t \times {\mathbb L}_{t}^{-k}$.

\begin{theorem}(Recursion of the private conditional PM \cite{charalambous-guvercin-djouadi:arxiv2026-04-26})\\
\label{thm:is-pbp}
\rev{Suppose for each $(t,k)$, there exists a Radon-Nikodym derivative  $\frac{Q_t^k(dy_t^k|x_t,u_{t-1}^{(K)})}{   \rho_t^k(dy_t^k)} =q_t^k(y_t^k|x_t,u_{t-1}^{(K)})$, where  
 $\rho_t^k(\cdot)\in {\cal M}_1({\mathbb Y}_t^k)$  \revg{is} a reference PM.}\\
(1) For each $k$, any $\{\pi^k,\pi^{-k}\}\in{\cal P}_{1,n}^k\times{\cal P}_{1,n}^{-k}$, $t\in T_+^{n-1}$ and $i_{t+1}^k\in {\mathbb I}_{t+1}^k$, the PM  $\xi_{t}^{k}[i_{t}^k]$ satisfies the recursion, 
\rev{
\begin{align}
&\xi_{t+1}^{k}[i_{t+1}^k] (dx_{t+1}, d\lambda_{t+1}^{-k}) \nonumber  \\
&= {\bf T}_{t+1}^{k}[y_{t+1}^{k}, u_t^k, \pi_t^{-k}(\cdot\big|\delta_t^{(K)}, \cdot),\xi_{t}^{k}[i_t^k] (\cdot)](dx_{t+1}, d\lambda_{t+1}^{-k}), \nonumber\\
&\xi_1^{k}[i_1^k](dx_1, d\lambda_1^{-k})= {\bf P}_1(dx_1, dy_1^{-k}| y_1^k), \nonumber\\
&{\bf T}_{t+1}^k[\cdot]=\begin{cases}\dfrac{\overline{\bf T}_{t+1}^k[\cdot]}{\int_{{\mathbb S}_{t+1}^{-k}}\overline{\bf T}_{t+1}^k[\cdot]}, & \mbox{if } \int_{{\mathbb  S}_{t+1}^{-k}}\overline{\bf T}_{t+1}^k[\cdot]>0,\\[1ex] \nu_{t+1}^k, & \mbox{if } \int_{{\mathbb  S}_{t+1}^{-k}}\overline{\bf T}_{t+1}^k[\cdot]=0, \end{cases} \label{apost_1}\\
&\overline{\bf T}_{t+1}^k[y_{t+1}^{k}, u_{t}^k, \pi_t^{-k}(\cdot\big|\delta_t^{(K)}, \cdot),\xi_{t}^{k} (\cdot)](dx_{t+1},d\lambda_{t+1}^{-k}) \nonumber\\
&\tri       \int_{{\mathbb X}_t} q_{t+1}^k(y_{t+1}^k|x_{t+1}, u_t^{(K)}) Q_{t+1}^{-k}(dy_{t+1}^{-k}\big|x_{t+1}, u_t^{(K)}) \nonumber \\
& . S_{t+1}(dx_{t+1}|x_{t}, u_t^{(K)})\prod_{j=1, j \neq k}^K \pi_t^j(du_t^{j}\big| \delta_t^{(K)} , \lambda_t^j) \nonumber \\
& . \, \xi_{t}^{k}[i_t^k] (dx_{t}, d\lambda_{t}^{-k}) \label{ope_is}
\end{align}
where $\nu_{t+1}^k\in{\cal M}_1({\mathbb X}_{t+1}\times{\mathbb L}_{t+1}^{-k})$ is an arbitrary fixed PM (likewise $\xi_1^k[i_1^k]\tri\nu_1^k$ if ${\mathbb P}\{Y_1^k\in dy_1\}=0$).}
(2) $\xi_{t}^{k}[i_t^k]$ depends on the actions $u_{1,t-1}^k$ and not on the policy $\pi^k\in{\cal P}_{1,t-1}^k$, i.e., ${\bf P}_{t}^{{\pi^k, \pi^{-k}}} (\cdot|i_t^k)={\bf P}_{t}^{{\pi^{-k}}} (\cdot|i_t^k)$, $\forall \pi^k$.
(3) The process $\{ \Xi_t^{k}[I_t^k]| t \in T_+^n\}$ is conditionally Markov w.r.t. $\{ \Delta_t^{(K)} | t \in T_+^n\}$, i.e., for any Borel $A\subseteq{\cal M}_1({\mathbb X}_{t+1}\times {\mathbb L}_{t+1}^{-k})$,
\begin{align}
{\mathbb  P}^{\pi^{k}, \pi^{-k}}\big\{\Xi_{t+1}^k \in A  \big| I_t^k, U_t^k\big\} ={\bf P}_{t+1}^{\pi^{-k}}\big(A  \big| \Xi_t^k, \Delta_t^{(K)}, U_t^k\big), \nonumber
\end{align}
$\forall  \pi^k \in {\cal P}_{1,n}^k$, $\forall t$.
\end{theorem}
\begin{proof}
See \cite{charalambous-guvercin-djouadi:arxiv2026-04-26}, with randomized in place of deterministic policies.
\end{proof}

By Theorem~\ref{thm:is-pbp}, $\xi_{t+1}^k$ is updated from $\xi_t^k$, the observation $y_{t+1}^k$, the value of the action $u_t^k$ only, and the opponents' policies evaluated at $\delta_t^{(K)}$. Unlike classical POMDPs,  $(\xi_t^k,\lambda_t^k)$ is not Markov, and therefore not a sufficient statistic; it becomes one when paired with the common information $\delta_t^{(K)}$, which leads to the semi-separated statistic below.

For each $k\in {\mathbb Z}_+^K$, we introduce the set of  {\it semi-separated policies}. 
\bea
  {\cal P}_{1,n}^{k,ss} \tri \Big\{  \pi_t^{k}(\cdot\big|\xi_t^k, \delta_t^{(K)}, \lambda_t^k)\in {\cal M}_1({\mathbb U}_t^k)\Big| t\in T_+^n\Big\}. \label{eq-ss}
\eea
Since $i_t^k$ specifies $\xi_t^k[i_t^k]$, a measurable function of $i_t^k$, we have ${\cal P}_{1,n}^{k,ss} =  {\cal P}_{1,n}^{k}$, $\forall k$; we write ${\cal P}_{1,n}^{-k,ss}\tri\prod_{j\neq k}{\cal P}_{1,n}^{j,ss}={\cal P}_{1,n}^{-k}$ and ${\cal P}_{1,n}^{(K),ss}\tri\prod_{k}{\cal P}_{1,n}^{k,ss}={\cal P}_{1,n}^{(K)}$. Then $g_t^k\tri(\xi_t^k,\delta_t^{(K)},\lambda_t^k)\in{\cal G}_t^{k,ss}$, where
\begin{align}
&{\cal G}_t^{k,ss}\tri {\cal M}_1({\mathbb X}_t \times {\mathbb L}_t^{-k}) \times {\mathbb D}_t^{(K)}\times {\mathbb L}_t^k. \label{ext_1}
\end{align}
It is now clear that in the value process (\ref{opt-ctg-g}) we can replace ${\cal P}_{t,n}^k$ by ${\cal P}_{t,n}^{k,ss}$.

\subsection{DP Equations and Verification for Semi-Separated Policies}
\rev{For  Borel spaces, the conditions for validity of necessity and \revg{verification} of Theorem~\ref{thm:dp} (below),    will require  existence of measurable selections etc.,  \cite{bertsekas-shreve1978,hernandezlerma-lasserre1996}. In Section~\ref{ex-pbp},    we show their validity under  Assumption~\ref{ass:fin}. }
\begin{theorem}(Best-response DP equations and verification)
\label{thm:dp}
Fix $k\in{\mathbb Z}_+^K$ and $\pi^{-k,o}\in{\cal P}_{1,n}^{-k,ss}$, and let $V_t^{\pi^{-k,o}}:{\cal G}_t^{k,ss}\rar{\mathbb R}$. \\
{\it Necessary Conditions.} \rev{Suppose  there exists a best-response policy $\pi^{k,o}\in{\cal P}_{1,n}^{k,ss}$.   Then ${\cal V}_{t}^{\pi^{k,o},\pi^{-k,o}}(I_t^k)={ V}_t^{\pi^{-k,o}}(\Xi_t^k,\Delta_t^{(K)},\Lambda_t^k  )$, ${\mathbb P}^{\pi^{k,o},\pi^{-k,o}}$-a.s., $\forall t$.} Moreover, ${ V}_t^{\pi^{-k,o}}(\cdot )$ 
 satisfies the DP equations: $\forall (\xi_t^k,\delta_t^{(K)},\lambda_t^k)\in{\cal G}_t^{k,ss}$,
\begin{align}
&{ V}_n^{\pi^{-k,o}}(\xi_n^k,\delta_n^{(K)}, \lambda_n^k  ) \label{dp_1_nnn-mn} \\
&=\inf_{\pi_n^k \in {\cal P}_n^{k,ss}}{\mathbb E}^{\pi^k,  \pi^{-k,o}}   \Big\{ \ell^{k}(n, X_n,U_n^k,  U_n^{-k}) \Big| \xi_n^k,\delta_n^{(K)}, \lambda_n^k \Big\}\nonumber  \\
&= \inf_{\pi_n^k \in {\cal P}_n^{k,ss}}\int_{ {\mathbb S}_n^{-k}\times  {\mathbb U}_n^{(K)}    }     {\ell^k}(n, x_n,u_n^k, u_n^{-k}) \pi_n^{k}(du_n^{k}\big|\delta_n^{(K)}, \lambda_n^k)  \nonumber \\
&.  \prod_{j=1, j \neq k}^K {\pi_n^{j,o}(du_n^{j}\big| \delta_n^{(K)} , \lambda_n^j)} \xi_{n}^{k} (dx_{n}, d\lambda_n^{-k}),   \label{dp_1_nnn_1-mn} \\
&{ V}_t^{\pi^{-k,o}}(\xi_t^k,\delta_t^{(K)},\lambda_t^k  )  = \inf_{\pi_t^k \in {\cal  P}_t^{k,ss}}  {\mathbb E}^{\pi^k,  \pi^{-k,o}}   \Big\{ \label{dp_2_mn} \\
&\hst \ell^{k}(t, X_t,U_t^k,  U_t^{-k}) \nonumber \\
&    +{ V}_{t+1}^{\pi^{-k,o}}(\Xi_{t+1}^k, \Delta_{t+1}^{(K)}, \Lambda_{t+1}^k  ) \Big| \xi_t^k,\delta_t^{(K)}, \lambda_t^k  \Big\}, \hso \forall t\in T_+^{n-1} \nonumber  \\
 &=  \inf_{\pi_t^k \in {\cal  P}_t^{k,ss}}  \Big\{  \int_{{\mathbb S}_t^{-k}\times  {\mathbb U}_t^{(K)}  }   \Big[ \ell^{k}(t, x_t,u_t^k,  u_t^{-k}) \nonumber \\
 & +  \int_{{\mathbb Y}_{t+1}^k\times {\mathbb X}_{t+1}  }  {V}_{t+1}^{\pi^{-k,o}}\big({\bf T}_{t+1}^{k}[y_{t+1}^{k},u_t^k, \nonumber  \\
 & \hst \pi_t^{-k,o}(\cdot\big| \delta_t^{(K)}, \cdot), \xi_t^k(\cdot)],   \nonumber  \\
 & \hst \delta_t^{(K)}, \lambda_t^k ,   y_{t+1}^k, u_t^k,    y_{t-T+1}^{-k}, u_{t-T}^{-k}\big)\nonumber \\
 &.S_{t+1}(dx_{t+1}\big|    x_{t}, u_t^k, u_t^{-k}) Q_{t+1}^k(dy_{t+1}^k\big|x_{t+1}, u_t^k, u_t^{-k})   \Big] \nonumber  \\
 &.  \pi_t^{k}(du_t^{k}\big|\delta_t^{(K)},\lambda_t^k)    \prod_{m=1,m\neq k}^K \pi_t^{m,o}(du_t^{m}\big|\delta_t^{(K)}, \lambda_t^{m}) \nonumber \\
 &. \xi_{t}^k(dx_{t}, d\lambda_{t}^{-k}),  \label{dp_1_na_m}
\end{align}
{\it Verification (Sufficient Conditions).} \rev{Suppose ${ V}_t^{\pi^{-k,o}}(\cdot), t=1, \ldots, n$ satisfies the above DP equations.  The  
 following hold.\\}
(1) ${ V}_t^{\pi^{-k,o}}(\Xi_t^k,\Delta_t^{(K)},\Lambda_t^k ) \leq J_{t,n}^{\pi^{k}, \pi^{-k,o}}(I_t^k)-a.s.$, $\forall \pi^k \in {\cal P}_{1,n}^k$, $\forall t\in T_+^n$.\\
(2) If $\pi^{k,o} \in {\cal P}_{1,n}^{k,ss}$ achieves the infimum in (\ref{dp_1_nnn-mn})--(\ref{dp_1_na_m}) at every $(\xi_t^k,\delta_t^{(K)},\lambda_{t}^k)$, then $\pi^{k,o}$ is optimal over ${\cal P}_{1,n}^k$ and ${V}_t^{\pi^{-k,o}}(\Xi_t^k,\Delta_t^{(K)},\Lambda_{t}^k)  = J_{t,n}^{\pi^{k,o}, \pi^{-k,o}}(I_t^k)-a.s.$, $\forall t$.
\end{theorem}
\begin{proof}
{Although} omitted, the derivation that every best-response policy (assuming it exists)  satisfies the DP equations follows from  \cite{charalambous-guvercin-djouadi:arxiv2026-04-26}, by replacing deterministic policies by  randomized policies: it makes use of the  smoothing property of conditional expectation  in   (\ref{opt-ctg-pbp-tc}) which in turn uses  the nested property  of Lemma~\ref{lem:precall}.(2),  and Theorem~\ref{thm:is-pbp}. We briefly illustrate  the verification arguments (they follow the classical centralized POMDP arguments \cite{kumar-varayia:B1986}). For (1), fix an arbitrary $\pi^k\in {\cal P}_{1,n}^{k,ss}={\cal P}_{1,n}^k$  and $t\in T_+^{n-1}$. By (\ref{dp_2_mn}), for every realization $i_t^k$ and $\xi_t^k$,
\begin{align}
&V_t^{\pi^{-k,o}}(\xi_t^k,\delta_t^{(K)},\lambda_t^k) \leq {\mathbb E}^{\pi^k,\pi^{-k,o}}\Big\{\ell^{k}(t,X_t,U_t^k,U_t^{-k}) \nonumber\\
&+V_{t+1}^{\pi^{-k,o}}(\Xi_{t+1}^k,\Delta_{t+1}^{(K)},\Lambda_{t+1}^k)\Big|\xi_t^k,\delta_t^{(K)},\lambda_t^k\Big\}, \label{ver-step}
\end{align}
because the left side is the infimum of the right side over $\pi_t^k$. When both sides are finite (Theorem~\ref{thm:exist-vp-mn}.(1)), iterating (\ref{ver-step}) from $t$ to $n$ with the smoothing  property along the nested patterns $I_t^k\subseteq I_{t+1}^k \subseteq \ldots \subseteq I_n^k$ (Lemma~\ref{lem:precall}.(2)) gives $V_t^{\pi^{-k,o}}\le {\mathbb E}^{\pi^k,\pi^{-k,o}}\{\sum_{j=t}^n \ell^{k}(j,X_j,U_j^k,U_j^{-k})|i_t^k\} = J_{t,n}^{\pi^k,\pi^{-k,o}}(i_t^k)$. For (2), (\ref{ver-step}) holds with equality at every $t$ for the minimizing $\pi^{k,o}$, and properties of expectation {give} the equalities.
\end{proof}

\begin{remark}(DP equations for deterministic policies)
\label{rem:det-ss}
For deterministic policies, (\ref{dp_1_nnn-mn})--(\ref{dp_1_na_m}) correspond to $\pi_t^k(du_t^k|\delta_t^{(K)}, \lambda_t^k)=\delta_{\gamma_t^k(\delta_t^{(K)}, \lambda_t^k)}(du_t^k)$, and $\inf_{\pi_t^k \in {\cal P}_t^{k,ss}}$ is replaced by the infimum over actions $\inf_{u_t^k \in {\mathbb U}_t^k}$, since conditioning on $i_t^k=\{\delta_t^{(K)}, \lambda_t^k\}$ specifies $u_t^k$. In both cases the stage optimization is over the current action of station $k$, not over its strategy space.
\end{remark}

\subsection{Existence, Piecewise Linearity, Deterministic Best Responses}
\label{ex-pbp}
This section utilizes Assumption~\ref{ass:fin} below; the derivations avoid lengthy measure theoretic arguments. 

\begin{assumption}(Finite spaces)\\
\label{ass:fin}
All spaces $\Xset_t,\Yset_t^k,\Uset_t^k$ are finite for all $(t,k)$, $\ell^k(t,\cdot)$ is real valued for every $k \in {\mathbb Z}_+^K$, and $M\tri \max_{k \in {\mathbb Z}_+^K}\|\ell^k\|_\infty<\infty$.
\end{assumption}

In view of Assumption~\ref{ass:fin} PMs are replaced by probability mass functions and integrals by sums over appropriate elements of finite spaces.

\begin{theorem}(Existence, uniqueness, piecewise linearity and deterministic best responses)
\label{thm:exist-vp-mn}\\
Suppose Assumption~\ref{ass:fin} holds. For every $k\in {\mathbb Z}_+^K$ and every fixed $\pi^{-k,o}\in {\cal P}_{1,n}^{-k}$:

(1) There exists a unique collection $\big\{V_t^{\pi^{-k,o}}: {\cal G}_t^{k,ss}\rar {\mathbb R}\big| t\in T_+^n\big\}$ satisfying (\ref{dp_1_nnn-mn})--(\ref{dp_1_na_m}) at every $g^k\in {\cal G}_t^{k,ss}$, and
\bea
\big| V_t^{\pi^{-k,o}}(g^k)\big| \leq (n-t+1) M, \; \forall g^k \in {\cal G}_t^{k,ss}. \label{bd_1}
\eea
For each fixed $(\delta_t^{(K)},\lambda_t^k)$, $\xi_t^k \mapsto V_t^{\pi^{-k,o}}(\xi_t^k,\delta_t^{(K)},\lambda_t^k)$ is the minimum of a finite family of affine functions of $\xi_t^k$; in particular it is concave, piecewise linear and continuous on ${\cal M}_1({\mathbb X}_t\times {\mathbb L}_t^{-k})$.

(2) At every $(t,g^k)$ the infimum in (\ref{dp_2_mn}), (\ref{dp_1_na_m}) is attained, and there exists a deterministic measurable minimizer $\gamma_t^{k,o}: {\cal G}_t^{k,ss} \rar {\mathbb U}_t^k$, i.e., $\pi_t^{k,o}(\cdot|g^k)\tri \delta_{\gamma_t^{k,o}(g^k)}(\cdot)$ achieves the infimum, $\forall (t,g^k)$.

(3) The statements of Theorem~\ref{thm:dp} hold for the solution of (1), and $\pi^{k,o}$ in Theorem~\ref{thm:dp}.(2) may be chosen deterministic, that is,   there exists {a} $\gamma^{k,\star}\in \Gamma_{1,n}^k$ with
\begin{align*}
J_n^k(\gamma^{k,\star},\pi^{-k,o})=\inf_{\pi^k \in {\cal P}_{1,n}^{k,ss}}J_n^k(\pi^k,\pi^{-k,o}).
\end{align*}
{(recall ${\cal P}_{1,n}^{k,ss}={\cal P}_{1,n}^{k}$).} 
\end{theorem}
\begin{proof}
(1) {\it Well-posedness.} By Assumption~\ref{ass:fin}, ${\mathbb D}_t^{(K)},{\mathbb L}_t^k$ are finite and ${\cal M}_1({\mathbb X}_t\times{\mathbb L}_t^{-k})$ is a compact simplex, so ${\cal G}_t^{k,ss}$ is a finite union of compact simplices. By backward induction, (\ref{dp_1_nnn-mn}) and (\ref{dp_1_na_m}) are finite sums of products of the bounded $\ell^k$, of $V_{t+1}^{\pi^{-k,o}}$ evaluated at ${\bf T}_{t+1}^k[\cdot]\in{\cal M}_1({\mathbb X}_{t+1}\times{\mathbb L}_{t+1}^{-k})$ 
and of finitely many probabilities; hence each $V_t^{\pi^{-k,o}}$ is defined and real valued on ${\cal G}_t^{k,ss}$, and $|\ell^{k}+V_{t+1}^{\pi^{-k,o}}|\le M+(n-t)M$ gives (\ref{bd_1}). Uniqueness holds because the recursion determines $V_t^{\pi^{-k,o}}$ pointwise from $V_{t+1}^{\pi^{-k,o}}$ once $\pi^{-k,o}$ is fixed.

(2) {\it Determinism.} Fix $(t,g^k)$ and define, for $u^k\in {\mathbb U}_t^k$,
\begin{align}
&c_t^k(u^k;g^k)\tri  \sum_{s_t^{-k}\in {\mathbb S}_t^{-k},\, u_t^{-k}\in {\mathbb U}_t^{-k}} \Big[\ell^{k}(t,x_t,u^k,u_t^{-k}) \nonumber \\
&+\sum_{y_{t+1}^k, x_{t+1}} V_{t+1}^{\pi^{-k,o}}\big({\bf T}_{t+1}^k[y_{t+1}^k,u^k,\pi_t^{-k,o}(\cdot|\delta_t^{(K)},\cdot), \nonumber\\
&\hst \xi_t^k(\cdot)],\ldots\big)\nonumber\\
&.S_{t+1}(x_{t+1}|x_t,u^k,u_t^{-k})Q_{t+1}^k(y_{t+1}^k|x_{t+1},u^k,u_t^{-k})\Big] \nonumber \\
&. \pi_t^{-k,o}(u_t^{-k}|\delta_t^{(K)},\lambda_t^{-k})\xi_t^k(x_t,\lambda_t^{-k}). \label{cval}
\end{align}
By (\ref{dp_1_na_m}) the objective is $\sum_{u^k} \pi_t^k(u^k|g^k) c_t^k(u^k;g^k)$, an affine functional of $\pi_t^k(\cdot|g^k)\in \Omega({\mathbb U}_t^k)$ {(the probability simplex),} so
\begin{align}
\min_{{ p}^k\in \Omega({\mathbb U}_t^k)} \sum_{u^k} p^k(u^k)\, c_t^k(u^k;g^k) = \min_{u^k\in {\mathbb U}_t^k} c_t^k(u^k;g^k),  \label{lp-fact}
\end{align}
attained at a vertex; ties are broken by the smallest index in a fixed enumeration of ${\mathbb U}_t^k$. Since the choice of $\pi_t^k(\cdot|g^{\prime k})$ affects (\ref{dp_1_na_m}) only through its value at $g^{\prime k}$, the infimum over $\pi_t^k\in{\cal P}_t^{k,ss}={\cal P}_t^{k}$ reduces to these pointwise minima.

{\it Piecewise linearity.} The {\it normalized} update ${\bf T}_{t+1}^k[\cdot]$ is a ratio of affine maps and is {\it not} affine in $\xi_t^k$; \rev{as usual we can consider  the {\it unnormalized}} operator $\overline{\bf T}_{t+1}^k[\cdot]$ of (\ref{ope_is}), which is affine in $\xi_t^k$, whose normalizing sum is affine in $\xi_t^k$ and is exactly the conditional probability weighting the continuation in (\ref{dp_1_na_m}). At $t=n$, by (\ref{dp_1_nnn-mn}), $V_n^{\pi^{-k,o}}$ is the minimum over the finite set ${\mathbb U}_n^k$ of expressions affine in $\xi_n^k$. Assume at $t+1$ that $V_{t+1}^{\pi^{-k,o}}(\cdot,\delta_{t+1}^{(K)},\lambda_{t+1}^k)=\min_{j\in {\cal J}}\langle a_j,\cdot\rangle$ for a finite family $\{a_j\}_{j\in{\cal J}}$. By positive homogeneity each continuation term enters (\ref{dp_1_na_m}) in the form
\begin{align}
&\Big(\sum_{s_{t+1}^{-k}}\overline{\bf T}_{t+1}^k[\cdot]\Big)\, V_{t+1}^{\pi^{-k,o}}\Big(\frac{\overline{\bf T}_{t+1}^k[\cdot]}{\sum_{s_{t+1}^{-k}}\overline{\bf T}_{t+1}^k[\cdot]},\cdot\Big) \nonumber \\
&\hst = \min_{j \in {\cal J}} \big\langle a_j, \overline{\bf T}_{t+1}^k[\cdot]\big\rangle, \label{pwl-step}
\end{align}
where, if the normalizing sum vanishes, the ratio is the default $\nu_{t+1}^k$ of (\ref{apost_1}) and both sides are $0$, since the nonnegative $\overline{\bf T}_{t+1}^k[\cdot]$ has zero sum; the right side is a minimum of finitely many affine functions of $\xi_t^k$. (On the simplex an affine functional $c+\langle a,\xi\rangle$ equals the linear functional $\langle a+c{\bf 1},\xi\rangle$, since $\sum\xi=1$, so the $a_j$ may be read as linear, as positive homogeneity requires). The stage-cost term is affine, so $c_t^k(u^k;\cdot)$, and by (\ref{lp-fact}) $V_t^{\pi^{-k,o}}$, are minima of finitely many affine functions of $\xi_t^k$. Measurability of $\gamma_t^{k,o}$ follows since $(\gamma_t^{k,o})^{-1}(u^k)$ is a finite intersection of the sub-level sets $\{c_t^k(u^k;\cdot)\le c_t^k(u^{\prime k};\cdot)\}$, closed in $\xi_t^k$ by continuity.

(3) Theorem~\ref{thm:dp}.(1) applies to the solution of (1), and Theorem~\ref{thm:dp}.(2) applies to the deterministic minimizer of (2); evaluating at $t=1$ gives the result.
\end{proof}

\smallskip
{\it Part (3) is a fixed-opponent {statement:}} the $K$ components of a behavior Nash equilibrium {cannot in general} be replaced {\it simultaneously} by deterministic best {responses (Example~\ref{prop:no-pure},} part {(c)).}

\section{Existence of a Decentralized Nash Equilibrium: Semi-Separated Policies}
\label{sec:pot}
We now establish a $K-$tuple at which {\it all} $K$ conditions (\ref{pbp}) hold {\it simultaneously}. The $K$ DP recursions are {\it coupled}, since $\pi^{-k,o}$ enters agent $k$'s recursion (\ref{dp_1_na_m}) as exogenous data, while agent $k$'s own optimizer must simultaneously appear as data for every other agent. A fixed-point argument across agents is required. With player-specific payoffs no potential is available, and {Example~\ref{prop:no-pure}} exhibits an instance possessing {\it no} deterministic equilibrium. We therefore establish existence in behavior policies.

\begin{theorem}(Existence of a decentralized Nash equilibrium in behavior policies)
\label{thm:exist-equilibrium}\\
Suppose Assumption~\ref{ass:fin} holds. There exists $\pi^{(K),o}=\{\pi^{1,o},\ldots,\pi^{K,o}\}\in {\cal P}_{1,n}^{(K),ss}={\cal P}_{1,n}^{(K)}$ which is a decentralized Nash equilibrium under delayed sharing, Definition~\ref{def-pbp}, relative to the full randomized class, i.e.
\begin{align}
&J_n^k(\pi^{k,o},\pi^{-k,o}) \leq J_n^k(\pi^{k},\pi^{-k,o}), \nonumber \\
&\hst \forall \pi^k \in {\cal P}_{1,n}^k, \hso \forall k \in {\mathbb Z}_+^K. \label{beh-nash}
\end{align}
 The same $K-$tuple is a Nash equilibrium relative to the semi-separated class, ${\cal P}_{1,n}^{k,ss}={\cal P}_{1,n}^{k}$, and its components may be written in the semi-separated form $\pi_t^{k,o}(\cdot\big|\xi_t^k,\delta_t^{(K)},\lambda_t^k)$.\\
  In general $\pi^{(K),o}$ {\it cannot} be taken deterministic {(Example~\ref{prop:no-pure}).}
\end{theorem}
\begin{proof}We give the main steps. 
{\it Step 1 (finite normal form).} By Assumption~\ref{ass:fin}, ${\mathbb I}_t^k$ is finite, so $\Gamma_t^k$ is finite with $|\Gamma_t^k|=|{\mathbb U}_t^k|^{|{\mathbb I}_t^k|}$, and so is $\Gamma_{1,n}^{(K)}$. Each $J_n^k:\Gamma_{1,n}^{(K)}\rar{\mathbb R}$ of (\ref{i8-cost_a}) is real valued with $|J_n^k|\le nM$, so ${\cal G}\tri \big({\mathbb Z}_+^K, \{\Gamma_{1,n}^k\}_{k=1}^K, \{J_n^k\}_{k=1}^K\big)$ is a finite $K-$player normal-form game. No minimization is performed: with $K$ distinct payoffs there is no single function on $\Gamma_{1,n}^{(K)}$ to minimize.

{\it Step 2 (mixed equilibrium).} By Nash's theorem \cite{nash1951}, ${\cal G}$ has a mixed equilibrium $\sigma^{(K),o}\in \prod_{k} {\cal M}_1(\Gamma_{1,n}^k)$, the agents randomize policies  independently.

{\it Step 3 (perfect recall).} The model defines a finite extensive-form game with initial probability  specified $X_1\sim S_1$ and transition probabilities of  $Y_t^{(K)}\sim Q_t^{(K)}$, $X_{t+1}\sim S_{t+1}$, and agent $k$ acting at the  information set specified by  $i_t^k$; simultaneity within a stage is represented by ordering the agents inside stage $t$ while withholding $u_t^{-k}$ from agent $k$, which is faithful to (\ref{r-s-1}) and adds no information. By Lemma~\ref{lem:precall}.(3) the game has perfect recall.

{\it Step 4 (Kuhn's theorem).} Two strategies of agent $k$ (mixed or behavior) are {\it realization equivalent} if, for {\it every} fixed $K-1$ tuple of the other agents, they induce the same joint PM of $(X_{1,n},Y_{1,n}^{(K)},U_{1,n}^{(K)})$. By Kuhn's theorem \cite{kuhn1953}, under perfect recall every mixed strategy has a realization-equivalent behavior strategy, and conversely. Let $\pi^{k,o}\in{\cal P}_{1,n}^k$ be realization equivalent to $\sigma^{k,o}$, $\forall k$.

{\it Step 5 (behavior equilibrium).} If $\tau^j,\tilde\tau^j$ are realization equivalent, then for every $\rho^{-j}$ and {\it every} $m$,
\begin{align}
J_n^m(\tau^j,\rho^{-j})=J_n^m(\tilde{\tau}^j,\rho^{-j}), \label{real-equiv}
\end{align}
since $J_n^m$ is the expectation of a fixed function of $(X_{1,n},Y_{1,n}^{(K)},U_{1,n}^{(K)})$; this holds for all $m$, not only $m=j$. Fix $k$ and $\pi^k\in{\cal P}_{1,n}^k$, and choose $\sigma^k$ realization equivalent to $\pi^k$. Applying (\ref{real-equiv}) $K$ times, one agent at a time (which is possible  at each swap because realization equivalence holds against arbitrary fixed $K-1$ tuples and the agents randomize independently) gives
\begin{align}
J_n^k(\pi^k,\pi^{-k,o})=J_n^k(\sigma^k,\pi^{-k,o})=\ldots=J_n^k(\sigma^k,\sigma^{-k,o}) \nonumber
\end{align}
and similarly  $J_n^k(\pi^{k,o},\pi^{-k,o})=J_n^k(\sigma^{k,o},\sigma^{-k,o})$; Step 2 gives $J_n^k(\sigma^{k,o},\sigma^{-k,o})\le J_n^k(\sigma^k,\sigma^{-k,o})$, which is (\ref{beh-nash}).
\end{proof}

\begin{remark}(Theorem~\ref{thm:exist-equilibrium} and the coupled DP equations)\\
\label{rem:coupled}
For $\pi^{(K)}\in{\cal P}_{1,n}^{(K)}$ let $V_t^{\pi^{-k}}$ be the solution of (\ref{dp_1_nnn-mn})--(\ref{dp_1_na_m}) with data $\pi^{-k}$ (Theorem~\ref{thm:exist-vp-mn}.(1)), $c_t^k$ the corresponding cost (\ref{cval}), $G_t^{k,ss}\tri(\Xi_t^k,\Delta_t^{(K)},\Lambda_t^k)$, and $D_t^k\tri\sum_{u}\pi_t^k(u|I_t^k)c_t^k(u;G_t^{k,ss})-V_t^{\pi^{-k}}(G_t^{k,ss})\geq 0$. The computation leading to (\ref{ver-step}) gives, with $J_{n+1,n}\tri V_{n+1}\tri 0$,
\begin{align*}
&J_{t,n}^{\pi^k,\pi^{-k}}(I_t^k)-V_t^{\pi^{-k}}(G_t^{k,ss})\\
&=D_t^k+{\mathbb E}^{\pi^{(K)}}\big\{J_{t+1,n}^{\pi^k,\pi^{-k}}(I_{t+1}^k)-V_{t+1}^{\pi^{-k}}(G_{t+1}^{k,ss})\big|I_t^k\big\},
\end{align*}
hence $J_n^k(\pi^{(K)})-{\mathbb E}\{V_1^{\pi^{-k}}(G_1^{k,ss})\}={\mathbb E}^{\pi^{(K)}}\{\sum_{t=1}^n D_t^k\}$, while ${\mathbb E}\{V_1^{\pi^{-k}}(G_1^{k,ss})\}=\inf_{\pi^k\in{\cal P}_{1,n}^k}J_n^k(\pi^k,\pi^{-k})$ by Theorems~\ref{thm:dp} and \ref{thm:exist-vp-mn}.(3). Thus the fixed-opponent DP characterizes agent $k$'s best-response set: $\pi^k$ is a best response to $\pi^{-k}$ if and only if, $\forall t$, $\pi_t^k(\cdot|I_t^k)$ is supported on $\arg\min_{u}c_t^k(u;G_t^{k,ss})$, ${\mathbb P}^{\pi^{(K)}}$-a.s. A Nash equilibrium is a $K-$tuple at which these $K$ best-response conditions, coupled through the data $\pi^{-k}$, hold simultaneously, i.e., a fixed point. In particular, each component $\pi^{k,o}$ of the equilibrium of Theorem~\ref{thm:exist-equilibrium} attains the minimum in its own DP equations, with data $\pi^{-k,o}$, along every history of positive probability. This simultaneous solution is obtained from the finite game of Step~1 through Nash's and Kuhn's theorems, not by iterating the DP equations.  On histories of zero probability the components produced by Kuhn's theorem need not attain the minimum (we do not claim such property).
\end{remark}

\ \

\begin{example}(A two-stage example solved through the coupled DP equations)
\label{prop:no-pure}\\
We present a POMDP with  $K=2$, $n=2$, $T=1$ and player-specific stage costs, which possesses a behavior Nash {equilibrium, obtained by solving} the  two coupled DP equations, but {does not possess} a  deterministic Nash equilibrium (pure policies).

{\it The POMDP.} ${\mathbb X}_1=\{0\}$, ${\mathbb X}_2=\{0,1\}$, $S_1(0)=1$, $S_2(x_2|x_1,u_1^{(2)})={\bf 1}\{x_2=u_1^2\}$ (indicator function); ${\mathbb U}_1^1={\mathbb U}_1^2={\mathbb U}_2^1=\{0,1\}$, ${\mathbb U}_2^2=\{0\}$; ${\mathbb Y}_1^1={\mathbb Y}_1^2={\mathbb Y}_2^2=\{0\}$, ${\mathbb Y}_2^1=\{0,1\}$, with $Q_2^1(y|x_2)=1-\epsilon$ if $y=x_2$ and $Q_2^1(y|x_2)=\epsilon$ otherwise, $0<\epsilon<\frac{1}{2}$. The sample payoffs  with  $a=u_1^1$, $b=u_1^2$, $c=u_2^1$, $y=y_2^1$ are specified by 
\begin{align}
&\ell^1(1,\cdot)={\bf 1}\{a\neq b\}, \hso \ell^1(2,x_2,\cdot)={\bf 1}\{c\neq x_2\}, \nonumber\\
&\ell^2(1,\cdot)={\bf 1}\{a= b\}, \hso \ell^2(2,x_2,\cdot)={\bf 1}\{c= x_2\}, \label{ex-mp}
\end{align}
i.e., stage $1$ is matching pennies, and at stage $2$ agent $1$ is rewarded and agent $2$ penalized when agent $1$ guesses $b=x_2$.  Assumption~\ref{ass:fin} holds and  $M=1$.

{\it Information.} With $T=1$, $\Delta_1^{(2)}=\{\emptyset\}$ and $\Delta_2^{(2)}=\{Y_1^{(2)}\}$ is trivial, while $\Lambda_2^1=\{Y_2^1,U_1^1\}$ and $\Lambda_2^2=\{Y_2^2,U_1^2\}$. Hence $i_2^1=(y,a)$: agent $1$ knows its own $a$ and the signal $y$, but not $b$. Let $p\tri\pi_1^1(0)$, $q\tri\pi_1^2(0)$ and $\pi_2^1(\cdot|y,a)$.

{\it {Agent $1$'s} DP.} By Theorem~\ref{thm:is-pbp}, $\xi_2^1$ is supported on $\{x_2=b,\ \lambda_2^2=(0,b)\}$; identifying it with a PM $\xi$ of $b$,
\begin{align}
\xi_2^1[y](b)=\frac{\pi_1^2(b)\,Q_2^1(y|b)}{\sum_{b'}\pi_1^2(b')\,Q_2^1(y|b')}, \label{ex-post}
\end{align}
which depends on the opponent's policy $\pi_1^2$ but not on $a$ (Theorem~\ref{thm:is-pbp}.(2)). By (\ref{dp_1_nnn-mn}), $V_2^1(\xi,\cdot)=\min_c\sum_b\xi(b){\bf 1}\{c\neq b\}=\min\{\xi(0),\xi(1)\}$, concave and piecewise linear (Theorem~\ref{thm:exist-vp-mn}), with minimizer $c=\arg\max_b\xi(b)$. By (\ref{dp_1_na_m}), since (\ref{ex-post}) does not depend on $a$,
\begin{align}
V_1^1&=\min_{a}\sum_b\pi_1^2(b){\bf 1}\{a\neq b\} \nonumber\\
&+\sum_y\min_c\sum_b\pi_1^2(b)Q_2^1(y|b){\bf 1}\{c\neq b\}. \label{ex-dp1}
\end{align}

{\it {Agent $2$'s} DP.} Agent $2$ has no choice at $t=2$; with $\xi_2^2(b',y,a)={\bf 1}\{b'=b\}Q_2^1(y|b)\pi_1^1(a)$, $V_2^2(b)=\sum_{y,a}Q_2^1(y|b)\pi_1^1(a)\pi_2^1(b|y,a)$ depends on {agent $1$'s} policies, and
\begin{align}
V_1^2=\min_{b}\Big\{\sum_a\pi_1^1(a){\bf 1}\{a=b\}+V_2^2(b)\Big\}. \label{ex-dp2}
\end{align}
The two systems are coupled: (\ref{ex-post})--(\ref{ex-dp1}) contain $\pi_1^2$, and (\ref{ex-dp2}) contains $\pi_1^1$ and $\pi_2^1$.

{\it (a) A behavior equilibrium.} Let $p=q=\frac{1}{2}$ and let {agent $1$'s} policy at $t=2$ be the fixed behavior map $\pi_2^{1,o}(c|y,a)={\bf 1}\{c=y\}$. When $q=\frac{1}{2}$, (\ref{ex-post}) gives $\xi_2^1[y](y)=1-\epsilon>\frac{1}{2}$, i.e., $\arg\max_b\xi_2^1[y](b)=y$, so the fixed behavior policy $c=y$ coincides with the (unique) DP minimizer on every positive-probability history, and $V_2^1=\epsilon$; in (\ref{ex-dp1}) both values of $a$ give $\frac{1}{2}+\epsilon$, so $p=\frac{1}{2}$ attains $V_1^1=\frac{1}{2}+\epsilon$. Given $p=\frac{1}{2}$ and $c=y$, $V_2^2(b)=1-\epsilon$ for both $b$, and in (\ref{ex-dp2}) both values of $b$ give $\frac{3}{2}-\epsilon$, so $q=\frac{1}{2}$ attains $V_1^2$. Thus each component attains its own DP minima, with the other's policy as data, along every positive-probability history, so the best-response characterization in Remark~\ref{rem:coupled} implies that the pair is a Nash equilibrium, with $J_2^1=\frac{1}{2}+\epsilon$ and $J_2^2=\frac{3}{2}-\epsilon$.

{\it (b) No deterministic equilibrium.} A deterministic profile has $q\in\{0,1\}$, say $q=1$, i.e., $b=0$. Then $\xi_2^1[y]=\delta_0$ for both $y$ by (\ref{ex-post}), and {agent $1$'s} best response must play $a=0$ and $c=0$ at both signals, each of which has positive probability since $\epsilon>0$. Against it {agent $2$'s} cost is $2$ for $b=0$ and $0$ for $b=1$, a strictly profitable deviation; $q=0$ is symmetric.

{\it (c) Best response versus equilibrium.} With $q=\frac{1}{2}$ fixed, (\ref{ex-dp1}) has a tie in $a$, and Theorem~\ref{thm:exist-vp-mn}.(2) returns the deterministic best response $a=0$, $c=y$; against it agent $2$ strictly prefers $b=1$ (cost $1-\epsilon$ instead of $2-\epsilon$). A deterministic best response to every fixed opponent policy exists, while no deterministic equilibrium exists.
\end{example}

\begin{corollary}(Exact potential and identical interest games)\\
\label{cor:pot}
Suppose Assumption~\ref{ass:fin} holds and there exists $\Phi: \Gamma_{1,n}^{(K)}\rar {\mathbb R}$ which is an {\it exact potential} for $\{J_n^k\}_{k=1}^K$ on the deterministic policy space, i.e., $\forall k$, $\forall \gamma^k, \gamma^{\prime k}\in \Gamma_{1,n}^k$, $\forall \gamma^{-k}\in \Gamma_{1,n}^{-k}$,
\begin{align}
J_n^k(\gamma^k,\gamma^{-k})-J_n^k(\gamma^{\prime k},\gamma^{-k})=\Phi(\gamma^k,\gamma^{-k})-\Phi(\gamma^{\prime k},\gamma^{-k}). \label{potential-id}
\end{align}
Then $\arg\min_{\Gamma_{1,n}^{(K)}}\Phi$ is nonempty and every $\gamma^{(K),o}$ in it is a {\it deterministic} decentralized Nash equilibrium relative to the full randomized class ${\cal P}_{1,n}^{(K)}$. In particular, if $\ell^1=\ldots=\ell^K=\ell$, then $\Phi\equiv J_n$ satisfies (\ref{potential-id}), which is the identical-interest case of \cite{monderer-shapley1996} and recovers the team-equilibrium existence result for  identical payoffs.
\end{corollary}
\begin{proof}
$\Phi$ attains its minimum on the finite set $\Gamma_{1,n}^{(K)}$; minimality and (\ref{potential-id}) give $J_n^k(\gamma^{k,o},\gamma^{-k,o})\le J_n^k(\gamma^k,\gamma^{-k,o})$, $\forall \gamma^k\in\Gamma_{1,n}^k$. By Theorem~\ref{thm:exist-vp-mn}.(3) with $\pi^{-k,o}=\gamma^{-k,o}$, $\inf_{\pi^k\in{\cal P}_{1,n}^k}J_n^k(\pi^k,\gamma^{-k,o})$ is attained by some $\gamma^{k,\star}\in\Gamma_{1,n}^k$, so it is $\ge J_n^k(\gamma^{k,o},\gamma^{-k,o})$, with the reverse inequality trivial.
\end{proof}

Hypothesis (\ref{potential-id}) is of much interest: the POMDP  of Example~\ref{prop:no-pure} admits no exact potential on $\Gamma_{1,2}^{(2)}$, since otherwise Corollary~\ref{cor:pot} would produce a deterministic equilibrium. Moreover, the static sufficient condition {$\ell^k=\ell+h^k(u^{-k})$} does not in general lift to the dynamic {model:} ${\mathbb E}\{\sum_{t=1}^n h^k(t,X_t,U_t^{-k})\}$ {may depend on $\pi^k$, since} agent $k$'s {actions affect} the future state through {$S_{t+1}$} and, through $\Delta_{t+T}^{(K)}$, the information on which the other agents act. 


\section{Existence of a Decentralized Nash Equilibrium: Separated and Information-State Policies}
\label{sec:sep-is}
Under Assumption~\ref{ass:fin}, we ask whether the equilibrium of Theorem~\ref{thm:exist-equilibrium} survives two compressions of the growing common component $\delta_t^{(K)}$ \cite{charalambous-guvercin-djouadi:arxiv2026-04-26}.

{\it Separated policies.} For $t\geq T+1$ let $\Theta_t[\Delta_t^{(K)}](dx_{t-T})\tri{\mathbb P}(X_{t-T}\in dx_{t-T}|\Delta_t^{(K)})$ be the centralized posterior of the delayed state given the common component ($\Theta_t$ is void for $t\leq T$) \rev{that \revg{satisfies} a Markov recursion \cite{charalambous-guvercin-djouadi:arxiv2026-04-26}.} $\Theta_t$ depends on realized actions, not on policies. The separated policies are ${\cal P}_{1,n}^{k,sep}\tri\{\pi_t^k(du_t^k|\xi_t^k,\theta_t,\lambda_t^k)|t\in T_+^n\}$, $\theta_t=\Theta_t[\delta_t^{(K)}]$. In general, existence of a Nash equilibrium {\it within} ${\cal P}_{1,n}^{(K),sep}$ is not established: $\delta_t^{(K)}\mapsto\theta_t$ may merge common histories at which the equilibrium of Theorem~\ref{thm:exist-equilibrium} acts differently, and perfect recall (Lemma~\ref{lem:precall}) concerns $i_t^k$, not $(\xi_t^k,\theta_t,\lambda_t^k)$.

\begin{proposition}(Separated policies under injectivity)
\label{prop:sep}
Suppose Assumption~\ref{ass:fin} holds and, for every $t\in\{T+1,\ldots,n\}$, $\delta_t^{(K)}\mapsto\Theta_t[\delta_t^{(K)}]$ is injective on ${\mathbb D}_t^{(K)}$, i.e., $\Delta_t^{(K)}$ and $\Theta_t[\Delta_t^{(K)}]$ generate the same information. Then ${\cal P}_{1,n}^{k,sep}={\cal P}_{1,n}^{k,ss}={\cal P}_{1,n}^{k}$, $\forall k$, and the equilibrium of Theorem~\ref{thm:exist-equilibrium} is a decentralized Nash equilibrium in the separated class.
\end{proposition}
\begin{proof}
By injectivity, $\delta_t^{(K)}$ is a function of $\theta_t$, so every function of $i_t^k=(\delta_t^{(K)},\lambda_t^k)$ is a function of $(\xi_t^k,\theta_t,\lambda_t^k)$; conversely, $(\xi_t^k[i_t^k],\theta_t,\lambda_t^k)$ is a function of $i_t^k$. Hence the separated class loses no information relative to the semi-separated class, and Theorem~\ref{thm:exist-equilibrium} applies.
\end{proof}

{\it Information-state policies.} Alternatively, $\delta_t^{(K)}$ may be compressed into the extended common-information statistic $\Psi_t^{(K)}[\Delta_t^{(K)}](dx_t,d\lambda_t^{(K)})\tri{\mathbb P}^{\pi^{(K)}}(X_t\in dx_t,\Lambda_t^{(K)}\in d\lambda_t^{(K)}|\Delta_t^{(K)})$  \rev{(that also satisfies a Markov recursion \cite{charalambous-guvercin-djouadi:arxiv2026-04-26}),} with information-state policies ${\cal P}_{1,n}^{k,is}\tri\{\pi_t^k(du_t^k|\xi_t^k,\psi_t^{(K)})|t\in T_+^n\}$, $\psi_t^{(K)}=\Psi_t^{(K)}[\delta_t^{(K)}]$. Unlike $\Theta_t$, $\Psi_t^{(K)}$ depends on the policies of {\it all} $K$ agents, including agent $k$'s own, so ${\cal P}_{1,n}^{k,is}$ is defined only relative to a reference $K-$tuple; we do not claim existence of an equilibrium in ${\cal P}_{1,n}^{(K),is}$ in general.

\begin{proposition}(Information-state representation under injectivity)
\label{prop:is}
Suppose Assumption~\ref{ass:fin} holds, let $\pi^{(K),o}$ be the equilibrium of Theorem~\ref{thm:exist-equilibrium}, and let $i_t^k\mapsto(\xi_t^k[i_t^k],\psi_t^{(K)}[\delta_t^{(K)}])$ be the reference-statistic maps generated by $\pi^{(K),o}$, held fixed (not recomputed) when unilateral deviations are evaluated. If, for every $(t,k)$, the map $i_t^k\mapsto(\xi_t^k[i_t^k],\psi_t^{(K)}[\delta_t^{(K)}])$ is injective on ${\mathbb I}_t^k$ (e.g., $\delta_t^{(K)}\mapsto\psi_t^{(K)}[\delta_t^{(K)}]$ and, for each $\delta_t^{(K)}$, $\lambda_t^k\mapsto\xi_t^k[\delta_t^{(K)},\lambda_t^k]$ are injective), then ${\cal P}_{1,n}^{k,is}={\cal P}_{1,n}^{k}$, $\forall k$, and $\pi^{(K),o}$ is a decentralized Nash equilibrium in the information-state class.
\end{proposition}
\begin{proof}
As for Proposition~\ref{prop:sep}, with $(\xi_t^k,\psi_t^{(K)})$ the fixed reference-statistic maps.
\end{proof}

Proposition~\ref{prop:is} is a representation result under injectivity, not an existence theorem for an endogenous, policy-dependent statistic: its hypothesis involves the equilibrium itself through $\xi_t^k$ and $\psi_t^{(K)}$, and conditions on the model primitives ensuring it are not given here.

\section{Conclusion}
\label{sec:concl}
We studied finite-horizon decentralized POMDPs with $T-$step delayed sharing in which each control station carries its own stage cost $\ell^k$ and payoff $J_n^k$, through decentralized Nash equilibria. Compressing each agent's data into the semi-separated statistic $(\xi_t^k,\delta_t^{(K)},\lambda_t^k)$, we obtained, for each agent and fixed opponent policies, DP equations over the current action with a verification theorem, a unique solution concave and piecewise linear in the private belief, and a deterministic best response. Existence of  Nash equilibrium in behavior policies is shown in the equivalent class of semi-separated policies (Theorem~\ref{thm:exist-equilibrium}); {along histories of positive probability these policies solve the coupled  DP equations (Remark~\ref{rem:coupled}).}  An illustrated  two-stage example is presented  with behavior equilibrium policies but without a deterministic equilibrium (Example~\ref{prop:no-pure}).  However,  a deterministic equilibrium exists under an exact potential, identical interest game-a degenerate case (Corollary~\ref{cor:pot}). Existence of equilibria within {the} further compressed {separated and information-state} classes is {discussed in Section~\ref{sec:sep-is}.}


\end{document}